\documentclass[lettersize,journal]{IEEEtran}
\usepackage{amsmath,amssymb,amsfonts}
\usepackage{xfrac}
\usepackage[nolist]{acronym}
\usepackage{algorithm}
\usepackage{algpseudocode}
\usepackage{array}
\usepackage{booktabs}
\usepackage{threeparttable}
\usepackage{textcomp}
\usepackage{stfloats}
\usepackage{url}
\usepackage{verbatim}
\usepackage{graphicx}
\usepackage{cite}
\DeclareMathOperator{\diag}{diag}
\DeclareMathOperator{\tr}{Tr}
\DeclareMathOperator{\vect}{vec}

\algnewcommand{\TRUE}{\textbf{true}}
\algnewcommand{\FALSE}{\textbf{false}}
\algnewcommand{\Not}{\textbf{not }}

\begin{document}
\begin{acronym}
        \acro{3GPP}{3rd generation partnership project}
        \acro{5G}{fifth generation of mobile networks}
        \acro{6G}{sixth generation of mobile networks}
        \acro{AI}{artificial intelligence}
        \acro{AO}{alternating optimization}
        \acro{AOA}{angle of arrival}
        \acro{AOD}{angle of departure}
        \acro{AWGN}{additive white Gaussian noise}
        \acro{BB}{Barzilai-Borwein}
        \acro{BS}{base station}
        \acro{BD-RIS}{beyond diagonal reconfigurable intelligent surface}
        \acro{CDF}{cumulative distribution function}
        \acro{CSI}{channel state information}
        \acro{CRB}{Cramér-Rao bound}
        \acro{DFT}{discrete Fourier transform}
        \acro{ETSI}{European Telecommunications Standards Institute}
        \acro{FIM}{flexible intelligent metasurface}
        \acro{ISAC}{Integrated Sensing and Communications}
        \acro{LOS}{line-of-sight}
        \acro{MIMO}{multiple-input multiple-output}
        \acro{MU-MIMO}{multi-user multiple-input multiple-output}
        \acro{MU-MISO}{multi-user multiple-input single-output}
        \acro{MLP}{multilayer perceptron}
        \acro{NLOS}{non-line-of-sight}
        \acro{NN}{neural network}
        \acro{NOMA}{non-orthogonal multiple access}
        \acro{OFDM}{orthogonal frequency division multiplex}
        \acro{PGA}{projected gradient ascent}
        \acro{ReLU}{rectified linear unit}
        \acro{RCG}{Riemannian conjugate gradient}
        \acro{RCS}{radar cross section}
        \acro{RIS}{reconfigurable intelligent surface}
        \acro{RF}{radio frequency}
        \acro{SCA}{successive convex approximation}
        \acro{SD}{sphere decoding}
        \acro{SISO}{single-input single-output}
        \acro{SIM}{stacked intelligent metasurface}
        \acro{SINR}{signal-to-interference-plus-noise ratio}
        \acro{SNR}{signal-to-noise ratio}
        \acro{STM}{strongest tap maximization}
        \acro{SVD}{singular value decomposition}
        \acro{UE}{user equipment}
        \acro{ULA}{uniform linear array}
\end{acronym}

\title{Cramér-Rao Bound-Aware Deformation Optimization for Flexible Intelligent Metasurfaces in Integrated Sensing and Communications}

\author{Pedro~H.~C.~de~Souza, Pei~Xiao,~\IEEEmembership{Senior~Member,~IEEE}, and~Luciano~Mendes,~\IEEEmembership{Member,~IEEE}
\thanks{Pedro H. C. Souza and Luciano Mendes are with the National Institute of Telecommunications  - Inatel, Sta. Rita do Sapucaí-MG, Brazil (e-mails: pedro.souza@posdoc.inatel.br, luciano@inatel.br). Pei Xiao is with the Institute for Communication Systems (ICS), Home for 5GIC \& 6GIC, University of Surrey, Guildford, Surrey, GU2 7XH, United Kingdom (e-mail: p.xiao@surrey.ac.uk). This work was supported by the following research projects and funding agencies: the Brasil 6G Project, supported by RNP/MCTI under Grant 01245.010604/2020-14; the xGMobile Project – EMBRAPII Inatel Competence Center for 5G and 6G Networks, code XGM-AFCCT-2026-7-10-2, funded by EMBRAPII/MCTI under Grant 052/2023 PPI IoT/Manufacturing 4.0 and by FAPEMIG under Grants PPE-00124-23, APQ-04523-23, APQ-05305-23, APQ-01558-24, APQ-03162-24, APQ-02782-25, BIS-00529-25, and RED-00194-23; CNPq under Grants 443974/2024-1, 318579/2025-1, 440288/2024-0, and 405014/2025-2; the SEMEAR Project, supported by FAPESP under Grant 22/09319-9; the SAMURAI Project, supported by FAPESP under Grant 20/05127-2; and the 5G and 6G Networks Competence Center, supported by Finep under Reference No. 1060/2, Contract No. 0-1-25-0883-00. We also acknowledge the support of ABRINT, MODIRUM | GESPI, NIC.br, Ericsson Brasil, and VOLKSWAGEN TRUCK \& BUS INDÚSTRIA E COMÉRCIO DE VEÍCULOS LTDA. This work was also supported in part by the U.K. Engineering and Physical Sciences Research Council under Grant EP/X013162/1.}
}

\markboth{Journal of \LaTeX\ Class Files,~Vol.~14, No.~8, August~2021}%
{Shell \MakeLowercase{\textit{et al.}}: A Sample Article Using IEEEtran.cls for IEEE Journals}


\maketitle

\begin{abstract}
We investigate a multi-user \ac{ISAC} system in which a \ac{FIM} operates as a signal reflector to improve both communication and sensing performance. A \ac{PGA} algorithm is proposed for optimizing the \ac{FIM} deformations, based on ascent directions provided by a multi-objective function. This function accounts for both multi-user communication performance, as measured by the achievable sum-rate, and a lower bound on the total variance of unbiased target-angle estimates, given by the \ac{CRB}. We also present an \ac{AO} framework for jointly optimizing the \ac{FIM} deformations, \ac{FIM} phase-shifts, and transmit beamforming matrix. Numerical results show that the proposed approach can significantly reduce the \ac{CRB} with a negligible loss in achievable sum-rate, particularly in comparison to conventional rigid \acp{RIS}.    
\end{abstract}


\section{Introduction}
\acresetall
\IEEEPARstart{T}{he} development of next-generation wireless communications is being driven by a plethora of emerging technologies and new methods for signal transmission and reception. Examples include new waveforms \cite{yin:25} and the use of \ac{AI} in communications \cite{piv:26,rodr:23}. More recently, \acp{RIS} \cite{bjorn:22} have also emerged as a promising technology, being heralded as a means for enabling intelligent signal propagation. The conventional \ac{RIS} can be summarized as a planar array of tunable resonant elements designed to dynamically and precisely manipulate the reflection of incident electromagnetic waves \cite{pedro:25}. In principle, a \ac{RIS}, or multiple \acp{RIS}, can be deployed to improve wireless signal propagation, by creating virtual \ac{LOS} propagation paths. Consequently, favorable propagation conditions for the signal transmission can be established even in \ac{NLOS} propagation scenarios.

Likewise, devices such as relays or repeaters are already widely used to assist signal transmission and reception in wireless communications. These devices actively forward signals, being capable even of detecting and decoding them before retransmission \cite{zhang:23}. However, they are typically equipped with costly and power-hungry \ac{RF} amplifiers and baseband signal processing units, potentially introducing additional noise and latency while increasing energy consumption. In contrast, \acp{RIS} are constituted by passive components, which can provide a low-cost and more energy-efficient alternative.

As a consequence, the main objective for using a \ac{RIS} is usually to increase the overall channel strength \cite{bjorn:22}, thus improving the quality of signal reception. This is achieved by configuring the \ac{RIS} passive elements such that the signal reflected by it combines coherently with the signal that propagates directly from the transmitter to the receiver(s). To realize the \ac{RIS} configuration, all its reflectors or elements are ideally modeled as unit modulus phase rotations, namely the phase-shift configuration. The conventional \ac{RIS} is, however, undergoing a series of new modifications and improvements as manifested in the recent literature \cite{busari:26}. Amid the interesting new developments, it is worth mentioning the \ac{BD-RIS} \cite{li:25} and \ac{SIM} \cite{zhangJ:26}, for example. More specifically, in this work we address the \ac{FIM}, where both the reflection phase-shifts and the surface deformations can be configured \cite{hu:26}.

The \ac{FIM} can augment signal propagation relative to conventional \acp{RIS}, since its geometrical reconfigurability, by way of controllable deformation, provides additional degrees of freedom for electromagnetic wave manipulation \cite{hu:26}. However, these additional degrees of freedom introduce new optimization challenges. Furthermore, given the increasing relevance of \ac{ISAC} in wireless networks \cite{singh:25,baj:26}, \ac{FIM} configurations should be optimized for both communication and sensing performance. In essence, \ac{ISAC} systems are based on the principle that the same physical components and waveforms can be employed to enable both sensing and communication functionalities \cite{baj:26}. As evidenced by the results reported in \cite{rliu:24}, \acp{RIS} are expected to play an important role in future \ac{ISAC} systems.

Results shown in recent works \cite{peng:26,ye:26,geng:26} also corroborate that reconfiguring the geometry of \ac{FIM} elements leads to improved communication rate and sensing accuracy in general, particularly in relation to the conventional \ac{RIS}. Moreover, in \cite{zhang:26} it is further demonstrated that the sensing accuracy, as expressed by the average sensing \ac{CRB}, can be improved while maintaining communication quality in \ac{FIM}-assisted \ac{ISAC} systems. The \ac{CRB} is also used in \cite{huang:26} to demonstrate that user fairness between communication
performance and sensing precision is achievable when considering \ac{NOMA} communications in \ac{FIM}-aided \ac{ISAC} systems. 

In this work we investigate \ac{ISAC} systems considering multi-user communications and target-angle estimates, where the \ac{FIM} works as a signal reflector placed between the transmitter and receivers/target. A \ac{PGA} algorithm is proposed for optimizing the \ac{FIM} deformations, for which the achievable sum-rate and \ac{CRB} metrics are jointly optimized. To the best of the authors’ knowledge, this is the first work to jointly address both metrics through a multi-objective optimization, while regarding the \ac{FIM} as a signal reflector rather than a transmitting or receiving antenna array. Previous works either assumed the more straightforward transmitting/receiving \acp{FIM} \cite{zhang:26} or only adopted the \ac{CRB} as a constraint in the optimization problem \cite{huang:26}. 

The main contributions of this work can be further detailed as follows:
\begin{itemize}
    \item Closed-form expressions are derived for the gradients of the multi-objective function used in the \ac{PGA} algorithm;
    \item An \ac{AO} framework is proposed, combining communication-centric beamforming and phase-shift optimization with a continuation-based projected gradient ascent algorithm for optimizing \ac{FIM} deformations;
    \item The proposed \ac{PGA} algorithm combines alternating \ac{BB} step sizes with Armijo backtracking. 
\end{itemize}
Building upon the results reported in \cite{rliu:24}, we further demonstrate through numerical simulations that the proposed algorithm achieves significantly reduced \ac{CRB} values with practically no loss in achievable sum-rate.

The remainder of this work is organized as follows: Section~\ref{sec:sysModel} presents the \ac{FIM}-assisted \ac{ISAC} system model and details the communication and sensing channels; in Section~\ref{sec:CommOpt} the joint beamforming and reflection optimization is introduced; Section~\ref{sec:SensProb} discusses the proposed \ac{PGA} algorithm and details the multi-objective function gradients; Section~\ref{sec:numResult} evaluates numerical results generated by simulations of the proposed \ac{FIM}-assisted \ac{ISAC} system and Section~\ref{sec:concl} concludes the paper.

\subsection{Notation}
Throughout this paper, italicized letters (e.g. $x$ or $X$) represent scalars, boldfaced lowercase letters (e.g. $\mathbf{x}$) represent vectors, and boldfaced uppercase letters (e.g. $\mathbf{X}$) denote matrices. The entry on the $i$th row and $j$th column of the matrix $\mathbf{X}$ is denoted by $X_{ij}$. The cardinality of a set $\mathcal{X}$ is denoted by $\#\mathcal{X}$. The sets of vectors (matrices) of dimension $X$ ($X\times Y$) with real and complex entries are correspondingly represented by $\mathbb{R}^{X}$ ($\mathbb{R}^{X\times Y}$) and $\mathbb{C}^{X}$ ($\mathbb{C}^{X\times Y}$). The transposition and conjugate transposition operations of a vector or matrix are represented as $\left(\cdot\right)^{\top}$ and $\left(\cdot\right)^{\dagger}$, respectively. The absolute value of the scalar $x \in \mathbb{R}$ or the modulus of $x \in \mathbb{C}$ is denoted by $\lvert x\rvert$. The real and imaginary parts of $z \in \mathbb{C}$ are denoted by $\Re\left\{z\right\}$ and $\Im\left\{z\right\}$. The $\ell_p$-norm, $p \geq 1$, of the vector $\mathbf{x} \in \mathbb{C}^{N}$ is given by $\|\mathbf{x}\|_p$. The squared Frobenius norm of a matrix, $\boldsymbol{X}$, is given by $\|\boldsymbol{X}\|_F^2 = \tr{(\boldsymbol{X}^{\dagger}\boldsymbol{X})}$, wherein $\tr{(\cdot)}$ denotes the matrix trace. The vectorization of a matrix $\mathbf{X} \in \mathbb{C}^{X\times Y}$ is given by $\vect\{\mathbf{X}\} \in \mathbb{C}^{XY}$. The $X\times X$ identity matrix is denoted by $\mathbf{I}_X$ and the $X\times Y$ matrix of all zeros is represented by $\mathbf{0}_{X\times Y}$. The operator $\lceil x\rceil$ returns the smallest integer greater than or equal to $x \in \mathbb{R}$. A random value drawn from the uniform distribution over the interval $\left[a,b\right]$ is denoted by $x \sim \mathcal{U} \left[a\text{,}b\right]$. The statistical expectation is represented by $\mathbb{E}[\cdot]$. Finally, $\langle \mathbf{Y},\mathbf{X}\rangle_F \triangleq \tr(\mathbf{X}^\dagger\mathbf{Y})$ for all $\mathbf{Y},\mathbf{X} \in \mathbb{C}^{X\times Y}$.

\section{System Model}\label{sec:sysModel}
Consider a downlink monostatic \ac{ISAC} system \cite{fliu:22}, where the downlink signals transmitted from the \ac{BS} to $K$ (single-antenna) users are also exploited to sense a single target through the reflected echo signals. For this, the \ac{BS} is equipped with $M$ transmit antennas and $M$ receive antennas, arranged as colocated \acp{ULA} with half-wavelength spacing. Therefore, the \ac{BS} uses its receive array to collect the target echoes. Moreover, let a flexible \ac{RIS} or \ac{FIM} with $N$ elements be located between the \ac{BS} and users/target, operating as a passive signal reflector, while also being represented by a \ac{ULA} with half-wavelength spacing between adjacent elements (undeformed surface). We assume that both the \ac{BS} and \ac{FIM} are free of self-interference \cite{rliu:24}.

We leverage a communication-centric \cite{baj:26} design in which the sensing functionality is implemented over an existing communications system model, such that the received signal at the $k$-th user in the $l$-th time slot is given by
\begin{equation}
    y_k[l] = \mathbf h_k\mathbf W\mathbf s[l] + n_k[l],
\end{equation}
where $\mathbf s[l] \in \mathbb{C}^K$ contains the information-bearing symbols for the $K$ users, $\mathbf W \in \mathbb{C}^{M\times K}$ is the transmitter precoding/beamforming matrix, $\mathbf h_k \in \mathbb{C}^{1\times M}$ represents the effective communication channel between the $k$-th user and the \ac{BS} and $n_k[l] \sim \mathcal{CN}(0\text{,}\sigma_k^2)$ is the \ac{AWGN} at the $k$-th user. More specifically, the effective communication channel between users and the \ac{BS} can be represented as
\begin{equation}
    \mathbf h_k = \mathbf g_k^\top + \mathbf u_k^\top \mathbf \Phi \mathbf \Upsilon,
\end{equation}
wherein $\mathbf \Upsilon \in \mathbb{C}^{N\times M}$ contains the channel coefficients for the \ac{BS}-\ac{FIM} communication link, whereas $\mathbf u_k \in \mathbb{C}^N$ and $\mathbf g_k \in \mathbb{C}^M$ are the direct channels between \ac{FIM}-users and \ac{BS}-users, respectively. Furthermore, note that the \ac{FIM} phase-shift configuration is given by $\mathbf \Phi \triangleq \diag{\{\boldsymbol{\phi}\}}$, for which $\boldsymbol{\phi} = \left[\phi_1\text{,}\phi_2\text{,}\dots\text{,}\phi_N\right]^\top \in \mathbb{C}^N$ represents the phase rotation or reflection coefficient configured for each \ac{FIM} element. 

\begin{figure}[!h]
	\centering
	\includegraphics[width=0.95\columnwidth,keepaspectratio]{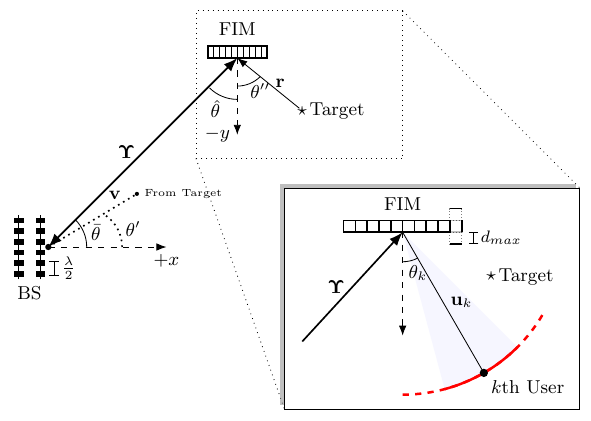}
	\caption{\ac{FIM}-assisted monostatic \ac{ISAC} system model, with an enlarged view of the \ac{FIM} deformations and associated communication and sensing links.}\label{fig:sysDiag}
\end{figure}

For the communication-centric design under consideration, note that no dedicated radar precoding is employed and that sensing relies only on the communication waveform. We discuss later in this work that sensing performance can be improved by optimizing the \ac{FIM} deformations, while the \ac{BS} beamforming matrix and \ac{FIM} phase-shifts are designed exclusively for communications. Therefore, the echo signal reflected by the target and then received by the \ac{BS} can be written as
\begin{equation}
    \mathbf z[l] = \gamma\boldsymbol{\Psi}\mathbf W\mathbf s[l] + \mathbf {n_z}[l],
\end{equation}
for which the overall sensing channel is given by $\boldsymbol{\Psi} = \boldsymbol{\psi}^\top \boldsymbol{\psi} \in \mathbb{C}^{M\times M}$, such that $\boldsymbol{\psi}\triangleq \mathbf v^\top + \mathbf r^\top\mathbf \Phi\mathbf \Upsilon$, $\gamma \sim \mathcal{CN}(0\text{,}\sigma_\gamma^2)$ is the complex-valued target reflection coefficient associated with the \ac{RCS} and $\mathbf {n_z}[l] \in \mathbb{C}^M$ is the \ac{AWGN} at the \ac{BS} receiver. Figure~\ref{fig:sysDiag} illustrates the system model under discussion.

Observe in Figure~\ref{fig:sysDiag} that $\bar{\theta}$ and $\theta_k$ are the \ac{AOD} for the \ac{BS}-\ac{FIM} and \ac{FIM}-users communication links, respectively. Additionally, see that $\theta^\prime$ and $\theta^{\prime\prime}$ are, correspondingly, the \ac{AOA} for the sensing channels between Target-\ac{BS} and Target-\ac{FIM}. These \acp{AOA} can be leveraged to localize the target, such that sensing here consists of estimating such angle parameters, as will be discussed later. The \ac{AOD} for the direct communication link between the \ac{BS}-users and the \ac{AOD}/\ac{AOA} for the \ac{FIM}-\ac{BS} sensing/communication link ($\hat{\theta}$) are defined similarly to the aforementioned angles. Consequently, we can now define the steering vector for the \ac{FIM} as
\begin{equation}\label{eq:FIMsv}
    \mathbf a(\theta)\triangleq \left[1\text{,}e^{-\jmath \pi\sin(\theta)}\text{,}\dots\text{,}e^{-\jmath (N-1)\pi\sin(\theta)}\right]^\top,
\end{equation}
where $\theta \in \{\hat{\theta}\text{,}\theta_k\text{,}\theta^{\prime\prime}\}$ is the \ac{AOA} or \ac{AOD} depending on the link under consideration. Likewise, the steering vector for the \ac{BS} can be defined as $b_m(\varphi) \triangleq e^{-\jmath m\pi\sin(\varphi)}/\sqrt M$, for $m \in \left\{0\text{,}1\text{,}\dots\text{,}M - 1\right\}$. The \ac{FIM} deformations, detailed in the enlarged portion of Figure~\ref{fig:sysDiag}, will then modify the \ac{FIM} steering vectors of \eqref{eq:FIMsv}, such that we have
\begin{equation}
    \tilde{a}_n(\theta) = a_n(\theta)e^{-\jmath 2\pi\cos(\theta)\sfrac{d_n}{d_{\max}}},
\end{equation}
for which it is assumed that the deformations are physically constrained to $d_n \in [-d_{\max},d_{\max}]$. As a result, the channel geometry can be modified with the extra degrees of freedom provided by the \ac{FIM} deformations.

\section{Communication-centric Joint Beamforming and Reflection Design}\label{sec:CommOpt}
Before presenting the optimization of the \ac{FIM} deformation for improving the \ac{ISAC} system performance, we introduce the optimization problem from a communication-centric standpoint. This allows a blockwise optimization of the coupled variables which would otherwise comprise a considerably more challenging optimization problem. Thus, for the communication-centric design the optimization problem is formulated as follows
\begin{subequations}\label{eq:CommProb}
    \begin{alignat}{1}
        \max_{\mathbf W,\boldsymbol{\phi}} \ & \sum_{k=1}^K {\log_2\left(1 + r_k\right)} \label{eq:CommProb_a} \\
        \text{s.t. } \ & \|\mathbf W\|_F^2 \leq P, \label{eq:CommProb_b}\\
                       & \vert\phi_n \vert = 1, \, \forall n . \label{eq:CommProb_c}
    \end{alignat}
\end{subequations}
where the \ac{SINR} is given by
\begin{equation}
    r_k = \frac{\vert\mathbf h_k\mathbf w_k\vert^2}{\displaystyle\sum_{j\neq k}{\vert\mathbf h_k\mathbf w_j\vert^2} + \sigma_k^2},    
\end{equation}
in which $\mathbf w_k$ is the $k$-th column of the beamforming matrix $\mathbf W$ and $j \in \left\{1\text{,}2\text{,}\dots\text{,}K\right\}$. Moreover, henceforward let the transmitted symbols be normalized accordingly, meaning that $\mathbb{E}[\mathbf s[l]\mathbf s[l]^\dagger] = \mathbf I_K$. Note also that a transmit power constraint is established in \eqref{eq:CommProb_b} and that we assume a lossless signal reflection for each \ac{FIM} element, hence the unit-modulus constraint in \eqref{eq:CommProb_c} for each \ac{FIM} reflection coefficient.

The objective function in \eqref{eq:CommProb_a} represents the achievable sum-rate, which is a widely adopted metric to evaluate the performance of multi-user communications \cite{fliu:22,rliu:24,zhang:26}. However, \eqref{eq:CommProb} is a non-convex problem given the coupled variables $\mathbf W$ and $\boldsymbol{\phi}$ in the objective function and also due to the unit-modulus constraint \cite{rliu:24}. Nevertheless, there are well-known methods available in the literature to address such problems and, in particular, we employ the transformations shown in \cite{rliu:24} to cast \eqref{eq:CommProb} into more tractable subproblems.

In the following, we determine a pair of subproblems to solve for $\boldsymbol{\phi}$ considering a fixed $\mathbf W$ and also for the reciprocal case. 

\subsection{\ac{FIM} Reflection Coefficients Optimization Sub-problem}\label{subsec:subProb}
More specifically, let $\mathbf D \in \mathbb{C}^{N\times N}$ and $\mathbf p \in \mathbb{C}^N$ be expressed as
\begin{subequations}
    \begin{alignat}{2}
        \mathbf D &= &&\sum_{k=1}^{K}{\sum_{j=1}^{K}{\vert c_k\vert^2\mathbf{t}_{(k,j)}\mathbf{t}_{(k,j)}^\dagger}}; \label{eq:phiD} \\
        \mathbf p &= &&\sum_{k=1}^{K}{c_k \mathbf{t}_{(k,k)}2\sqrt{1+r_k}} \label{eq:phiP} \\
        & &&- \sum_{k=1}^{K}{\sum_{j=1}^{K}{2\vert c_k\vert^2(\mathbf g_k^\top \mathbf w_j)\mathbf{t}_{(k,j)}}}, \nonumber
    \end{alignat}
\end{subequations}
where $\mathbf t_{(k,j)} = \diag(\mathbf{w}_j^\dagger \mathbf \Upsilon^\dagger)\mathbf u_k^*$ and also let $c_k \in \mathbb{C}$ be written as
\begin{equation}
    c_k =\frac{\mathbf h_k\mathbf w_k\sqrt{1 + r_k}}{\displaystyle\sum_{j=1}^{K}{\vert\mathbf h_k\mathbf w_j\vert^2+\sigma_k^2}}.
\end{equation}
Consequently, it can be shown \cite{rliu:24} that the optimization problem for $\boldsymbol{\phi}$ may be formulated as
\begin{subequations} \label{eq:phiProb}
    \begin{alignat}{1}
        \min_{\boldsymbol{\phi}} \ & \boldsymbol{\phi}^\dagger\mathbf D\boldsymbol{\phi} - \Re{\left\{\mathbf p^\dagger\boldsymbol{\phi}\right\}} \label{eq:phiProb_a} \\
        \text{s.t. } \ & \vert\phi_n \vert = 1, \, \forall n , \label{eq:phiProb_c}
    \end{alignat}
\end{subequations}
which can be readily solved by a \ac{RCG} algorithm over the complex circle manifold \cite{towns:16}, provided that $r_k$, $c_k$ and $\mathbf{w}_k$, $\forall k$, are fixed.

\subsection{Beamforming Matrix Optimization Sub-problem}
We begin by considering that $\mathbf x_{(k,j)} = \lvert c_k\rvert\mathbf{h}_k\mathbf{T}_j$ and $\mathbf q_k = 2c_k\mathbf h_k^\dagger\sqrt{1+r_k}$, such that matrix $\mathbf X \in \mathbb{C}^{K^2\times MK}$ and vector $\mathbf q \in \mathbb{C}^{MK}$ are arranged according to
\begin{subequations}
    \begin{alignat}{1}
        \mathbf X &= \left[\mathbf x_{(1,1)}\text{,}\mathbf x_{(1,2)}\text{,}\dots\text{,}\mathbf x_{(1,K)}\text{,}\dots\text{,}\mathbf x_{(K,1)}\text{,}\dots\text{,}\mathbf x_{(K,K)}\right]^\top; \label{eq:Wx} \\
        \mathbf q &= \left[\mathbf q_1^\top\text{,}\mathbf q_2^\top\text{,}\dots\text{,}\mathbf q_K^\top\right]^\top, \label{eq:Wq}
    \end{alignat}
\end{subequations}
given that $\mathbf{T}_j = \left[\mathbf{0}_{M\times M(j-1)} \ \mathbf{I}_M \ \mathbf{0}_{M\times M(K-j)}\right]$.

Therefore, it can be demonstrated \cite{rliu:24} that the optimization of the transmit beamforming may be expressed as the following convex problem:
\begin{subequations} \label{eq:WProb}
    \begin{alignat}{1}
        \min_{\mathbf w} \ &\|\mathbf X \mathbf w\|_2^2 - \Re{\left\{\mathbf q^\dagger\mathbf{w}\right\}} \\
        \text{s.t. } \ & \|\mathbf w\|_2^2\le P,
    \end{alignat}
\end{subequations}
where $\mathbf w = \left[\mathbf w_1^\top\text{,}\mathbf w_2^\top\text{,}\dots\text{,}\mathbf w_K^\top\right]^\top$ and also considering that the values for $r_k$, $c_k$ and $\boldsymbol{\phi}$ are fixed.

\section{Joint Beamforming, Reflection and Deformation Design for ISAC}\label{sec:SensProb}
In this section, the optimization of the transmit beamforming matrix and \ac{FIM} reflection coefficients, described in Section~\ref{sec:CommOpt}, is incorporated into an \ac{AO} framework alongside the proposed \ac{FIM} deformation optimization. For optimizing the deformation variables $\mathbf d \in \mathbb{R}^{N}$, first note that they appear in the complex exponential terms of the \ac{FIM} steering vector, which results in highly coupled variables since the deformations will affect both the communications and sensing channels. This becomes even more problematic when jointly considering the effect of the phase rotation introduced by the deformations on the \ac{SINR} and \ac{CRB}.

In order to determine the sensing performance, recall that in this work we use the accuracy of target-angle estimates as measured by the \ac{CRB}, which provides a lower bound on the variance of any unbiased estimator of a deterministic parameter \cite{kay:93}. Therefore, let the unknown target parameters be defined as $ \boldsymbol{\xi} \triangleq \left[\theta^\prime\text{,}\theta^{\prime\prime}\text{,}\Re{\{\gamma\}}\text{,}\Im{\{\gamma\}}\right]^\top$ and $\boldsymbol{\eta} \triangleq \gamma\vect\{\boldsymbol{\Psi}\mathbf W\mathbf S\}$ as the noise-free echo signal, for which $\mathbf S = \left[\mathbf s[1]\text{,}\mathbf s[2]\text{,}\dots\text{,}\mathbf s[L]\right]$. Each entry of the Fisher information matrix, $\mathbf F \in \mathbb{R}^{4\times 4}$, can be then obtained as follows \cite{kay:93,shen:10}
\begin{equation}\label{eq:fishIM}
    F_{ij} = \frac{2}{\sigma_{\mathbf z}^2}\Re{\left\{\frac{\partial\boldsymbol{\eta}^\dagger}{\partial\xi_i}\frac{\partial\boldsymbol{\eta}}{\partial\xi_j}\right\}},
\end{equation}
by assuming the complex observation of $\mathbf Z = \boldsymbol{\eta} + \vect\{\mathbf {N_z}\}$, wherein $\mathbf {N_z} \triangleq \left[\mathbf {n_z}[1]\text{,}\mathbf {n_z}[2]\text{,}\dots\text{,}\mathbf {n_z}[L]\right]$, and such that $\mathbf Z \sim \mathcal{CN}(\boldsymbol{\eta}\text{,}\sigma_{\mathbf z}^2\mathbf I_{ML})$. Consequently, the aggregate \ac{CRB} of the target-angle estimates $\theta^\prime$ and $\theta^{\prime\prime}$ can be expressed as \cite{shen:10,rliu:24}
\begin{equation}\label{eq:CRBeq}
    \tr{\left[\left(\mathbf F_{(1,1)} - \mathbf F_{(1,2)}\mathbf F_{(2,2)}^{-1}\mathbf F_{(2,1)}\right)^{-1}\right]},
\end{equation}
where $\mathbf F_{(I,J)}$ are $2\times 2$ sub-matrices partitioned from the Fisher information matrix of \eqref{eq:fishIM}. The derived expressions for these sub-matrices are presented in Appendix~\ref{apx:CRBderivs}.

\subsection{Projected Gradient Ascent Algorithm}
A \ac{PGA} algorithm is proposed for optimizing the \ac{FIM} deformations, for which the ascent direction is given as follows
\begin{equation}\label{eq:PGAasc}
    \nabla_{\mathbf d}f_\delta = \nabla_{\mathbf d}f_\mathrm{R} - \delta\nabla_{\mathbf d}f_\mathrm{S},
\end{equation}
wherein $f_\delta$ is the (multi-objective) function to be maximized, $\nabla_{\mathbf d}f_\delta \triangleq \left[\partial f_\delta/\partial d_1\text{,}\partial f_\delta/\partial d_2\text{,}\dots\text{,}\partial f_\delta/\partial d_N\right]^\top$ are the partial derivatives of $f_\delta$ with respect to each \ac{FIM} deformation, $f_\mathrm{R} = \sum_{k=1}^K {\log_2\left(1 + r_k\right)}$ is the achievable sum-rate for all users, $\delta$ is the homotopy/continuation parameter \cite{allg:03} and $f_\mathrm{S}$ is given by \eqref{eq:CRBeq}. Therefore, each iteration of the \ac{PGA} ($i \in \{0\text{,}1\text{,}\dots\text{,}I - 1\}$) can be expressed as
\begin{equation}\label{eq:PGAstep}
    \mathbf d^{(i + 1)} = \Pi_\mathcal{D}\left[\mathbf d^{(i)} +  \alpha\nabla_{\mathbf d}f_\delta\right],
\end{equation}
with $\mathcal{D} = [-d_{\max},d_{\max}]^N$ representing the box constraints and $\alpha$ denoting the step size. All the partial derivatives required to compute \eqref{eq:PGAstep} are provided in Appendix~\ref{apx:PGAderivs}.

The proposed \ac{PGA} algorithm also employs a step size determined by the \ac{BB} method \cite{barz:88}, such that the ascent step size becomes  
\begin{subequations}
    \begin{alignat}{1}
        \alpha = -\frac{\boldsymbol{\rho}^\top \boldsymbol{\rho}}{\boldsymbol{\rho}^\top \boldsymbol{\mu}}; \label{eq:BBstep_a} \\
        \alpha = -\frac{\boldsymbol{\rho}^\top \boldsymbol{\mu}}{\boldsymbol{\mu}^\top \boldsymbol{\mu}}, \label{eq:BBstep_b}
    \end{alignat}
\end{subequations}
where $\boldsymbol{\rho} = \mathbf d^{i} - \mathbf d^{(i - 1)}$ and $\boldsymbol{\mu} = (\nabla_{\mathbf d}f_\delta)^{i} - (\nabla_{\mathbf d}f_\delta)^{(i - 1)}$. Note that for odd iterations \eqref{eq:BBstep_a} is used and \eqref{eq:BBstep_b} is ascribed otherwise. The \ac{BB} method uses information from previous iterations to estimate the local curvature of the function to be maximized, thereby adapting the step size to the estimated local curvature. Moreover, alternating between \eqref{eq:BBstep_a} and \eqref{eq:BBstep_b} allows for more flexible step sizes with each iteration \cite{dai:05}. The proposed \ac{PGA} algorithm is presented in Algorithm~\ref{alg:PGA_homotopy}.

Initially, a reference sum-rate is provided for normalizing $f_\mathrm{R}$, by computing the sum-rate with a previously optimized $\mathbf d$. For establishing a normalizing value for $f_\mathrm{S}$, Algorithm~\ref{alg:PGA_homotopy} is executed using $\delta = 0$, consequently optimizing $\mathbf d$ only for the sum-rate maximization. The resulting scalars, $f_\mathrm{R_0}$ and $f_\mathrm{S_0}$, respectively, normalize the gradient of \eqref{eq:PGAasc}, as shown in Algorithm~\ref{alg:PGA_homotopy}. Furthermore, the resulting $f_\mathrm{R}$ from the sum-rate maximization-only run, that is, $f_\mathrm{Rref}$, is also used for establishing a trade-off between sum-rate maximization and \ac{CRB} minimization. This is done in Algorithm~\ref{alg:PGA_homotopy} by backtracking the gradient ascent step, $\alpha$, whenever the new sum-rate result falls below a given reference determined by $(1 - \epsilon)f_\mathrm{Rref}$, where $0 < \epsilon < 1$. The backtracking is furthermore employed whenever the Armijo \cite[Sec.~3.1]{noc:06} condition is not satisfied, which ensures a sufficient increase for $f_\delta$ ($\mathcal{F}_\delta $) across accepted gradient ascent iterations. Finally, see in Algorithm~\ref{alg:PGA_homotopy} that $ 0 < \beta < 1$ controls the backtracking by reducing the step size, $0 < \zeta < 1$ is a small constant \cite{noc:06} and $\Delta$ is also a small constant that determines the convergence threshold.    
%
\begin{algorithm}[h!]
\caption{Projected Gradient Ascent Algorithm}
\label{alg:PGA_homotopy}
\begin{algorithmic}[1]
\Function{PGA}{$\mathbf d_0$,$\delta$,$\epsilon$,$\beta$,$\zeta$,$\Delta$,$f_\mathrm{R_0}$,$f_\mathrm{S_0}$,$f_\mathrm{Rref}$}

    \For{$i = 0,\ldots,I - 1$}
        \State $\mathcal{F}^{(i)}_{\nabla_{\mathbf d}} = \nabla_{\mathbf d}f_\mathrm{R}/f_\mathrm{R_0} - \delta\nabla_{\mathbf d}f_\mathrm{S}/f_\mathrm{S_0}$
        
        \If{$i = 0$}
            \State $\alpha \gets d_{\max}/\|\mathcal{F}_{\nabla_{\mathbf d}}\|_{\infty}$
        \Else
            \If{$i\bmod 2 = 1$}
                \State $\alpha\gets
                -\sfrac{\boldsymbol{\rho}^\top \boldsymbol{\rho}}{\boldsymbol{\rho}^\top \boldsymbol{\mu}}$
                \Comment{\eqref{eq:BBstep_a}}
            \Else
                \State $\alpha\gets
                -\sfrac{\boldsymbol{\rho}^\top \boldsymbol{\mu}}{\boldsymbol{\mu}^\top \boldsymbol{\mu}}$
                \Comment{\eqref{eq:BBstep_b}}
            \EndIf
        \EndIf
        
        \State $\mathrm{accepted}\gets\FALSE$
        \For{$b=1,\ldots,B$}
            \State $\widetilde{\mathbf d}\gets\min{\left(\mathbf d^{(i)} + \alpha\mathcal{F}_{\nabla_{\mathbf d}},d_\text{max}\right)}$
            \State $\mathbf d^{(i + 1)}\gets\max{(\widetilde{\mathbf d}\text{,}-d_\text{max})}$
            \If{$f_\mathrm{R}\left(\mathbf d^{(i + 1)}\right) < (1 - \epsilon)f_\mathrm{Rref}$}
                \State $\alpha\gets\beta\alpha$
                \State \textbf{continue}
            \EndIf
            \State $\widetilde{f_\mathrm{R}}\gets f_\mathrm{R}\left(\mathbf d^{(i + 1)}\right)/f_\mathrm{R_0}$
            \State $\widetilde{f_\mathrm{S}}\gets f_\mathrm{S}\left(\mathbf d^{(i + 1)}\right)/f_\mathrm{S_0}$
            \State $\mathcal{F}^{(i + 1)}_\delta = \widetilde{f_\mathrm{R}} - \delta\widetilde{f_\mathrm{S}}$
            \State $\boldsymbol{\varrho} \gets \mathbf d^{(i + 1)} - \mathbf d^{(i)}$
            \If{$\mathcal{F}^{(i + 1)}_\delta \geq \mathcal{F}^{(i)}_\delta + \zeta\mathcal{F}_{\nabla_{\mathbf d}}^\top\boldsymbol{\boldsymbol{\varrho}}$}
                \State $\mathrm{accepted}\gets\TRUE$
                \State \textbf{break}
            \EndIf
            \State $\alpha\gets\beta\alpha$
        \EndFor
        
        \If{\Not $\mathrm{accepted}$}
            \State \textbf{break}
        \EndIf

        \If{$\mathcal{F}^{(i + 1)}_\delta - \mathcal{F}^{(i)}_\delta < \Delta$}
            \State \textbf{break}
        \EndIf
    \EndFor

\State \Return $\mathbf d$, $f_\mathrm{R}\left(\mathbf d\right)$, $f_\mathrm{S}\left(\mathbf d\right)$ 
\EndFunction

\end{algorithmic}
\end{algorithm}

\subsection{Alternating Optimization Framework}
The \ac{FIM} phase-shifts, $\mathbf \Phi$, transmitter beamforming matrix, $\mathbf W$, and the \ac{FIM} deformations, $\mathbf d$, are jointly optimized within the \ac{AO} framework presented in Algorithm~\ref{alg:AO_framework}. Firstly, observe in Algorithm~\ref{alg:AO_framework} that the channel gain maximization is considered as an initial optimization for the variable $\boldsymbol{\phi}$ as follows \cite{rliu:24}:
\begin{subequations} \label{eq:phiInit}
    \begin{alignat}{1}
        \max_{\boldsymbol{\phi}} \ & \|\boldsymbol{\psi}\|_2^2 + \|\mathbf H\|_F^2 \\
        \text{s.t. } \ & \vert\phi_n \vert = 1, \, \forall n,
    \end{alignat}
\end{subequations}
where $\mathbf H = \left[\mathbf h_1\text{,}\mathbf h_2\text{,}\dots\text{,}\mathbf h_K\right]^\top \in \mathbb{C}^{K\times M}$. Similarly, $\mathbf W$ is also initialized according to  
\begin{subequations} \label{eq:wInit}
    \begin{alignat}{1}
        \max_{\mathbf W} \ & \|\mathbf C \mathbf W\|_F^2 \\
        \text{s.t. } \ & \|\mathbf W\|_F^2 = 1,
    \end{alignat}
\end{subequations}
for which $\mathbf C \triangleq [\boldsymbol{\psi}^\top\text{,}\mathbf H^\top]^\top$.
\begin{algorithm}[h!]
\caption{Alternating Optimization Framework}
\label{alg:AO_framework}
\begin{algorithmic}[1]
    \State Initialize $\mathbf d \gets \mathbf{0}_{N}$
    \State Initialize $\boldsymbol{\phi}$ \eqref{eq:phiInit} and $\mathbf W$ \eqref{eq:wInit} using an \ac{RCG} solver
    \State $\mathbf W \gets \sqrt{P}\mathbf W$
    \While{\Not $\mathrm{converged}$}
        \State Update $\mathbf D$ \eqref{eq:phiD} and $\mathbf p$ \eqref{eq:phiP}
        \State Solve \eqref{eq:phiProb} (Optimize for $\boldsymbol{\phi}$)
        \State Update $\mathbf X$ \eqref{eq:Wx} and $\mathbf q$ \eqref{eq:Wq}
        \State Solve \eqref{eq:WProb} (Optimize for $\mathbf W$)
        \State $\mathbf d_0$, $f_\mathrm{Rref}$, $f_\mathrm{S_0}$ $\gets$ \Call{PGA}{$\mathbf d$,$0$,$\dots$,$1$,$-\infty$}
        \Comment{Algorithm~\ref{alg:PGA_homotopy}}
        \For{$\delta \gets \delta_1,\delta_2,\ldots,1$}
            \State $\mathbf d_0$, $f_\mathrm{R}$, $f_\mathrm{S}$ $\gets$ \Call{PGA}{$\mathbf d_0$,$\delta$,$\dots$}
            \If{$f_\mathrm{R} \geq (1 - \epsilon)f_\mathrm{Rref} \land f_\mathrm{S} < f_\mathrm{Sbest}$}
            \State $\mathbf d \gets \mathbf d_0$
            \State $f_\mathrm{Sbest} \gets f_\mathrm{S}$
            \EndIf
        \EndFor
    \EndWhile
    \State \Return $\boldsymbol{\phi}$, $\mathbf W$, $\mathbf d$
\end{algorithmic}
\end{algorithm}

Moreover, note in Algorithm~\ref{alg:AO_framework} that a continuation strategy is adopted \cite{allg:03}, whereby the continuation parameter, $\delta$, can be progressively varied and each intermediate solution is subsequently used to initialize $\mathbf d$ for the next optimization round. This facilitates the joint maximization of the achievable sum-rate for all users while minimizing the aggregate \ac{CRB}. To elaborate, observe that for fixed \ac{FIM} deformations, the beamforming and reflection coefficients optimization subproblems seek to improve the achievable sum-rate. Additionally, for a fixed continuation parameter and positive ascent step sizes, the Armijo condition also ensures that accepted \ac{PGA} iterations yield non-decreasing values of the normalized objective function. The numerical performance of Algorithm~\ref{alg:AO_framework} is evaluated in Section~\ref{sec:numResult}.

Finally, as to the overall computational complexity of Algorithm~\ref{alg:AO_framework}, note that it is dominated by the optimization of $\boldsymbol{\phi}$ and $\mathbf W$ with a cost of $O(N^{3.5} + M^{3.5}K^{3.5})$ per iteration \cite{rliu:24}. Moreover, each gradient ascent iteration in Algorithm~\ref{alg:PGA_homotopy} results in a cost of $\mathcal O(NMK^2 + NM^2K)$. However, by ordering matrix multiplications accordingly, the latter cost can be reduced to $\mathcal O(NK(M + K))$. 

\section{Numerical Results}\label{sec:numResult}
In this section, the average sum-rate, $\mathbb{E}[f_\mathrm{R}]$, and the average \ac{CRB}, $\mathbb{E}[f_\mathrm{S}]$, are evaluated. We employ Monte Carlo simulations with multiple channel realizations to estimate the aforementioned average values. For each channel realization, consider the following:
\begin{subequations}
    \begin{alignat}{1}
        \mathbf \Upsilon &= \sqrt{\frac{\Omega\kappa}{1 + \kappa}}\mathbf \Upsilon^{\mathrm{LOS}} + \sqrt{\frac{\Omega}{M(1 + \kappa)}}\mathbf \Upsilon^{\mathrm{NLOS}}; \label{eq:ch_a} \\
        \mathbf v &= \sqrt{\Xi} \mathbf b(\theta^\prime); \quad \mathbf r = \sqrt{\Gamma} \tilde{\mathbf a}(\theta^{\prime\prime}), \label{eq:ch_b}
    \end{alignat}
\end{subequations}
in which the BS-FIM channel\footnote{For simplicity, only the deterministic \ac{LOS} components are assumed to vary with the \ac{FIM} deformations.}, $\mathbf \Upsilon$, follows a Rician fading model such that $\Upsilon_{nm}^{\mathrm{NLOS}} \sim \mathcal{CN}(0\text{,}1)$ and $\Upsilon^{\mathrm{LOS}} \triangleq \tilde{\mathbf a}(\hat{\theta})\mathbf b(\bar{\theta})^\top$. Moreover, $\kappa$ is the Rician factor and $\Omega$ represents the large-scale (distance dependent) path loss. Likewise, for the sensing channels $\mathbf v$ and $\mathbf r$, we have $\Xi$ and $\Gamma$ as the large-scale path losses, respectively. Note that the sensing channels of \eqref{eq:ch_b} are considered \ac{LOS} channels \cite{rliu:24}, and that the channel coefficients for the direct channels between \ac{FIM}-users and \ac{BS}-users are defined similarly to the \ac{BS}-\ac{FIM} channel of \eqref{eq:ch_a}. The main simulation parameters are presented in Table~\ref{tbl:params}.        
\begin{table}[h!]
    \centering
    \caption{System model parameters for the Monte Carlo simulations.}\label{tbl:params}
    \begin{threeparttable}
        \setlength{\tabcolsep}{1mm}
        \begin{tabular}{m{0.45\columnwidth} m{0.45\columnwidth}} \toprule
            \textbf{Parameter} & \textbf{Value} \\
            \cmidrule(lr){1-1}\cmidrule(lr){2-2}
            $M$ & $6$ \\[0.5em]
            $K$ & $4$ \\[0.5em]
            $L$ & $1024$ \\[0.5em]
            $\sigma_k^2 \triangleq \sigma_{\mathbf z}^2$ & $10^{-12}$ ($-90$ dBm), $\forall k$ \\[0.5em]
            $\sigma_\gamma^2$ & $1$ [a] \\[0.5em]
            $P$ & $32$ dBm \\[0.5em]
            $d_{\max} $ & $\lambda$ \cite{hu:26} \\[0.5em]
            $\kappa$ & $10^{\frac{3}{10}}$ ($3$ dB) \\[0.5em]
            $\theta^{\prime\prime} \equiv \bar{\theta}$ & $\frac{\pi}{4}$ \\[0.5em]
            $\hat{\theta}$ & $-\frac{\pi}{4}$ \\[0.5em]
            $\theta_k$ & $\sim \mathcal{U}\left[0\text{,}\frac{\pi}{2}\right]$ \\[0.5em]
            $\Omega$ & $10^{-3} d^{-2.2}$ ($d = 50$ m) \\[0.5em]
            $\Omega^{\mathrm{FIM-users}}$ & $10^{-3} d^{-2.3}$ ($d = 8$ m) \\[0.5em]
            $\Omega^{\mathrm{BS-users}}$ & $10^{-3} d^{-3.5}$ [b] \\[0.5em]
            $\Xi$ & $10^{-3} d^{-2.4}$ [b] \\[0.5em]
            $\Gamma$ & $10^{-3} d^{-2.2}$ ($d = 3$ m) \\\bottomrule
        \end{tabular}
        \begin{tablenotes}
          \footnotesize
          \item[a] The \ac{CRB} is conditional to a normalized true parameter of $\gamma = 1$.
          \item[b] Remaining path distances and angles are readily obtainable \cite{rliu:24}.
        \end{tablenotes}
    \end{threeparttable}
\end{table}

\subsection{Average Sum-rate and Average \ac{CRB} Evaluation}
\begin{figure}[h!]
	\centering
	\includegraphics[width=0.95\columnwidth,keepaspectratio]{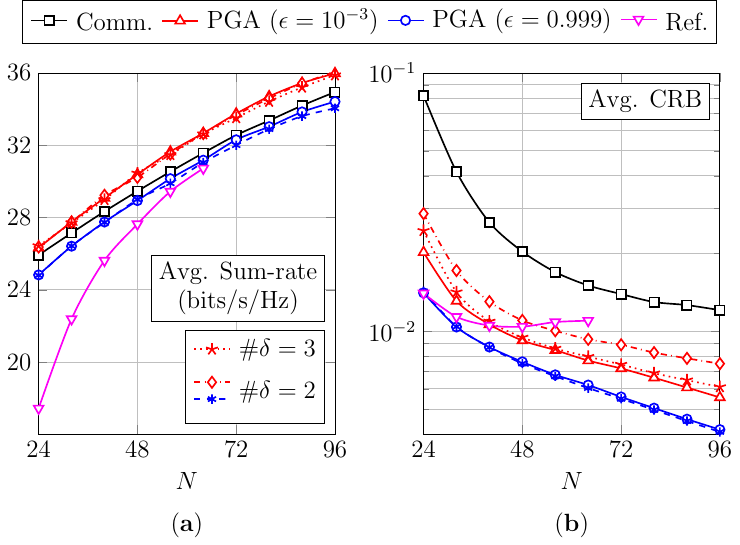}
	\caption{The average sum-rate (a) and \ac{CRB} (b) results are evaluated for the proposed Algorithm~\ref{alg:AO_framework} (\ac{PGA}), the \ac{CRB}-constrained joint beamforming and reflection design of \cite{rliu:24} (Ref.) and the communication-centric design (Comm.). A total of $2\times10^3$ channel realizations were averaged for each \ac{FIM} with $N \in \{24\text{,}32\text{,}\dots\text{,}96\}$ elements.}\label{fig:AvgSR-CRB}
\end{figure}

In Figure~\ref{fig:AvgSR-CRB}, the average sum-rate (a) and \ac{CRB} (b) results are evaluated for a range of different numbers of \ac{FIM} elements, considering the proposed Algorithm~\ref{alg:AO_framework} (\ac{PGA}), the \ac{CRB}-constrained joint beamforming and reflection design of \cite{rliu:24} (Ref.) as well as the communication-centric design only (Comm.). To elaborate, communication-centric means that only the beamforming matrix and the phase-shifts of a rigid \ac{RIS} are optimized for sum-rate maximization, and that the deformations are thus not configured. The joint optimization of \cite{rliu:24} addresses otherwise a sum-rate maximization problem constrained by the \ac{CRB} for a rigid \ac{RIS}. Consequently, the average sum-rate results obtained from the communication-centric design can be used as a target benchmark for Algorithm~\ref{alg:AO_framework}, since its optimization is not affected by a performance trade-off between sum-rate and \ac{CRB}. Alternatively, the results from the joint optimization of \cite{rliu:24} can be used as reference benchmark for the average \ac{CRB} obtained by Algorithm~\ref{alg:AO_framework}. Therefore, a reference threshold of $0.02$ \cite{rliu:24} is henceforth chosen for the target \ac{CRB} benchmark. Note that the fixed parameters of Algorithm~\ref{alg:PGA_homotopy} are as follows: (i) $\beta = 0.5$; (ii) $\zeta = 10^{-4}$; (iii) $\Delta = 10^{-6}$; (iv) $I = 50$ and (v) $B = 30$. Additionally, reference values chosen for the continuation parameter are $\delta \in \{0\text{,}10^{-4}\text{,}3\times 10^{-4}\text{,}10^{-3}\text{,}3\times 10^{-3}\text{,}\dots\text{,}1\}$ ($\#\delta = 10$), where the subsets $\delta \in \{0\text{,}10^{-1}\text{,}1\}$ ($\#\delta = 3$) and $\delta \in \{0\text{,}1\}$ ($\#\delta = 2$) are also taken into account.

Observe in Figure~\ref{fig:AvgSR-CRB} (a) that the average sum-rate for both the communication-centric design and the joint optimization design agrees well with the results reported in \cite{rliu:24}, serving accordingly as a benchmark for the \ac{PGA} algorithm proposed in this work. From Figure~\ref{fig:AvgSR-CRB} (a), it becomes clear that a more rigorous tolerance setting ($\epsilon = 10^{-3}$) on the sum-rate reference (i.e. $(1 - \epsilon)f_\mathrm{Rref}$) results in an improved average sum-rate. However, as shown in Figure~\ref{fig:AvgSR-CRB} (b), the average \ac{CRB} values achieved are noticeably higher than in the case where the tolerance setting is less stringent ($\epsilon = 0.999$). A stricter rate constraint can force the algorithm to reject steps that would otherwise reduce the \ac{CRB}. The average sum-rate obtained by Algorithm~\ref{alg:AO_framework} is nonetheless superior to the reference joint optimization results for the entire range of points analyzed.    

Moreover, note in Figure~\ref{fig:AvgSR-CRB} (b) that reducing the number of continuation stages worsens the average \ac{CRB} results when $\epsilon = 10^{-3}$, but it has a smaller effect on the average sum-rate, as illustrated in Figure~\ref{fig:AvgSR-CRB} (a). Nevertheless, the average \ac{CRB} results are in general lower than the reference joint optimization of \cite{rliu:24} and still well below the benchmark value of $0.02$, while the sum-rate results remain roughly equal to the communication-centric benchmark. Therefore, a favorable trade-off can be achieved with Algorithm~\ref{alg:AO_framework}.

For the sake of completeness, the average runtime results associated with Algorithm~\ref{alg:AO_framework} are also evaluated in Table~\ref{tbl:runt}. These results were obtained by a consumer computer with the AMD Ryzen(TM) $5$ $3600$XT processor and $32$ GB of RAM, running the Ubuntu $24.04.5$ LTS operating system. A total of $1000$ Monte Carlo runs were averaged, with the average runtime for each variable optimization call being also shown in Table~\ref{tbl:runt} (alongside the standard deviation values). The simulation parameters remain unchanged in relation to Figure~\ref{fig:AvgSR-CRB}, for which the representative scenario with $N = 64$ and $\epsilon = 0.999$ was selected. The results demonstrate that on average more time is spent optimizing the \ac{FIM} deformations, with the beamforming matrix and phase-shifts optimization showing comparable runtime results. In addition to that, it is shown in Table~\ref{tbl:runt} that more continuation stages can increase significantly the runtime necessary for optimizing the \ac{FIM} deformations.          
\begin{table}[h!]
    \centering
    \caption{Average runtime results for Algorithm~\ref{alg:AO_framework}.}\label{tbl:runt}
    \begin{threeparttable}
        \scriptsize
        \setlength{\tabcolsep}{1mm}
        \begin{tabular}{m{0.05\columnwidth} m{0.175\columnwidth} m{0.2\columnwidth} m{0.2125\columnwidth} m{0.225\columnwidth}} \toprule
            & \textbf{Call (ms)} & & \textbf{Run (ms)} & \\
            \cmidrule(lr){2-3}\cmidrule(lr){4-5}
            & $\#\delta = 2$ & $\#\delta = 10$ & $\#\delta = 2$ & $\#\delta = 10$ \\
            $\boldsymbol{\phi}$ & 10.460 (4.855) & 10.300 (4.682) & 176.473 (109.020) & 171.338 (100.428) \\[0.5em]
            $\mathbf W$ & 10.078 (1.837) & 10.049 (1.896) & 170.032 (99.171) & 167.164 (92.080) \\[0.5em]
            $\mathbf d$ & 45.288 (7.427) & 251.639 (56.147) & 764.098 (375.175) & 4186.01 (1852.99) \\[0.5em]
            Total & 65.997 & 272.159 & 1113.51 & 4527.37 \\\bottomrule
        \end{tabular}
    \end{threeparttable}
\end{table}

\subsection{Cumulative Distribution Function of the \ac{CRB}}
\begin{figure}[h!]
	\centering
	\includegraphics[width=0.66\columnwidth,keepaspectratio]{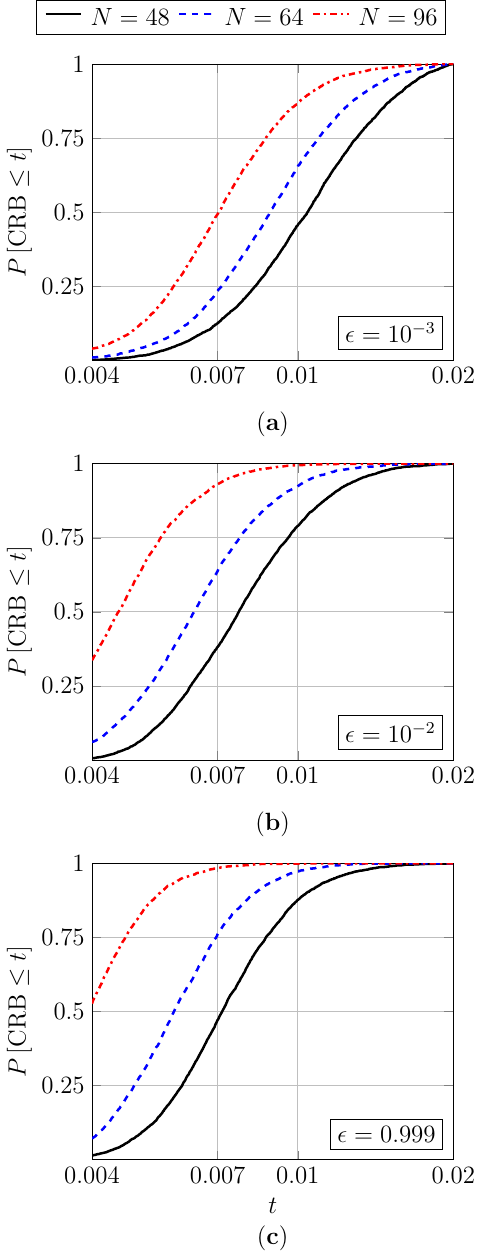}
	\caption{The empirical \ac{CDF} of the \ac{CRB} is evaluated considering $N \in \{48\text{,}64\text{,}96\}$ \ac{FIM} elements and different sum-rate tolerances: (a) $\epsilon=10^{-3}$, (b) $\epsilon=10^{-2}$, and (c) $\epsilon=0.999$. Each \ac{CDF} is estimated from $5\times10^3$ channel realizations.}\label{fig:CDF-CRB}
\end{figure}

Although the average \ac{CRB} is useful for evaluating the general trade-off achieved by the proposed \ac{PGA} algorithm, it can give an incomplete evaluation. From the average results it is not possible to surmise how the instantaneous\footnote{The \ac{CRB} value associated with an individual channel realization.} \ac{CRB} values are distributed. This is important when the instantaneous \ac{CRB} is required to remain below the benchmark value of $0.02$, for example. Therefore, the estimated \ac{CDF} for the \ac{CRB} is evaluated in Figure~\ref{fig:CDF-CRB}, where Monte Carlo simulations of multiple channel realizations are used to estimate $P\left[\mathrm{CRB} \leq t\right]$ for \acp{FIM} with different numbers of elements. The \ac{PGA} algorithm parameters are identical to those used for generating the results of Figure~\ref{fig:AvgSR-CRB}, except that now only $\delta \in \{0\text{,}1\}$ is evaluated.

By comparing Figures~\ref{fig:CDF-CRB} (a) and (c), one can verify that a less stringent tolerance for $\epsilon = 0.999$ significantly increases the probability of lower \ac{CRB} values, as expected. More interestingly, observe that an increase in the number of \ac{FIM} elements can result in considerably lower values for the \ac{CRB}, which is particularly noticeable in Figures~\ref{fig:CDF-CRB} (b) and (c) for $N = 96$. In conclusion, these results show that the proposed Algorithm~\ref{alg:AO_framework} is able to maintain reasonably low values for the instantaneous \ac{CRB}, particularly for larger numbers of \ac{FIM} elements.

\section{Conclusion}\label{sec:concl}
A multi-user \ac{FIM}-assisted \ac{ISAC} system is investigated in this work and a \ac{PGA} algorithm is proposed in order to configure the \ac{FIM} deformations. Closed-form gradients of the multi-objective function were derived to determine the ascent direction. Moreover, an \ac{AO} framework was developed to jointly optimize the transmit beamforming matrix, \ac{FIM} reflection coefficients, and \ac{FIM} deformations. Numerical results generated via Monte Carlo simulations demonstrate that the proposed algorithm effectively exploits the extra degrees of freedom provided by the \ac{FIM}. The simulations show that the proposed design can lower the angular \ac{CRB} while maintaining an average sum-rate close to that of the rigid \ac{RIS} benchmark.

Future work could evaluate the proposed algorithm under more practical assumptions, including more realistic channel models, practical channel estimation procedures, and target-dependent complex \ac{RCS} reflection coefficients.

{\appendices
\section{}\label{apx:CRBderivs}
For the sake of brevity, let $\mathbf F_{(1,1)} \triangleq \mathbf F_{I}$, $\mathbf F_{(1,2)} \triangleq \mathbf F_{II}$, $\mathbf F_{(2,1)} \triangleq \mathbf F_{III}$, $\mathbf F_{(2,2)} \triangleq \mathbf F_{IV}$, then by applying the identity $\vect\{\cdot\}^\dagger\vect\{\cdot\} = \tr{\left(\cdot\right)}$ while operating with \eqref{eq:fishIM} yields
\begin{equation}
    \overline{\mathbf F}_{I} = \tau\lvert\gamma\rvert^2
    \begin{bmatrix}
        \|\mathbf A \mathbf W\|_F^2
        &
        \langle \mathbf A\mathbf W,\mathbf B\mathbf W\rangle_F
        \\
        \langle \mathbf A\mathbf W,\mathbf B\mathbf W\rangle_F
        &
       \|\mathbf B \mathbf W\|_F^2
    \end{bmatrix},
\end{equation}
where $\mathbf F_{I} = \Re{\{\overline{\mathbf F}_{I}\}}$ and $\tau = 2L/\sigma_{\mathbf z}^2$, assuming that $\mathbf S\mathbf S^\dagger = L\mathbf I_K$. Furthermore, since $\partial\boldsymbol{\eta}/\partial \theta^\prime = \gamma\vect\{\partial\boldsymbol{\Psi}/\partial \theta^\prime\mathbf W\mathbf S\}$ (similarly for $\theta^{\prime\prime}$), we thus also have
\begin{subequations}
    \begin{align}
        \frac{\partial\boldsymbol{\Psi}}{\partial \theta^\prime} &= \mathbf A = \mathbf v\frac{\partial \mathbf v^\top}{\partial \theta^\prime} + \frac{\partial \mathbf v}{\partial \theta^\prime}\mathbf v^\top 
        + \boldsymbol{\chi}\frac{\partial \mathbf v^\top}{\partial \theta^\prime} + \frac{\partial \mathbf v}{\partial \theta^\prime}\boldsymbol{\chi}^\top; \\
        \frac{\partial\boldsymbol{\Psi}}{\partial \theta^{\prime\prime}} &= \mathbf B = \frac{\partial \boldsymbol{\chi}}{\partial \theta^{\prime\prime}}\mathbf v^\top + \mathbf v\frac{\partial \boldsymbol{\chi}^\top}{\partial \theta^{\prime\prime}} 
        + \boldsymbol{\chi}\frac{\partial \boldsymbol{\chi}^\top}{\partial \theta^{\prime\prime}} + \frac{\partial \boldsymbol{\chi}}{\partial \theta^{\prime\prime}}\boldsymbol{\chi}^\top, \label{eq:partDer_b}
    \end{align}
\end{subequations}
wherein $\boldsymbol{\chi} \triangleq \mathbf \Upsilon^\top \mathbf \Phi\mathbf r$.

Moreover, note that $\vect\{\cdot\}^\dagger\left[\partial\boldsymbol{\eta}/\partial \Re{\{\gamma\}} \ \partial\boldsymbol{\eta}/\partial \Im{\{\gamma\}}\right] = \tr{\left(\cdot\right)}\left[1 \ \jmath\right]$, resulting in
\begin{equation}\label{eq:Ftwo}
    \mathbf F_{II} = \tau
    \begin{bmatrix}
        \Re\left\{a\right\}&-\Im\left\{a\right\}\\
        \Re\left\{b\right\}&-\Im\left\{b\right\}
    \end{bmatrix},
\end{equation}
where we used $a = \langle \mathbf A \mathbf W,\gamma^* \boldsymbol{\Psi}\mathbf W\rangle_F$, $b = \langle \mathbf B \mathbf W,\gamma^* \boldsymbol{\Psi}\mathbf W\rangle_F$ and the fact that $\Re{\{x\left[1 \  \jmath \right]\}} = \left[\Re\{x\} \  -\Im\{x\}\right]$, for $x \in \mathbb{C}$. Since $F_{III} = F_{II}^\top$, then what remains to be defined is $\mathbf F_{IV} = \tau \|\boldsymbol{\Psi} \mathbf W\|_F^2\mathbf I_2$, which follows directly from the steps already shown here.

Finally, the remaining partial derivatives with respect to the target angular parameters are given by
\begin{subequations}
    \begin{alignat}{1}
        \frac{\partial v_m}{\partial \theta^\prime} &= -\jmath m\pi \cos(\theta^\prime) v_m; \\
        \frac{\partial r_n}{\partial \theta^{\prime\prime}} &= -\jmath\left[n\pi\cos(\theta^{\prime\prime}) - \varkappa\sin(\theta^{\prime\prime})d_n\right] r_n, \label{eq:finalPDer_b}
    \end{alignat}
\end{subequations}
in which $\varkappa = 2\pi/d_{\max}$. Note that \eqref{eq:finalPDer_b} is applicable to \eqref{eq:partDer_b} since $\partial \boldsymbol{\chi}/\partial \theta^{\prime\prime} = \mathbf \Upsilon^\top \mathbf \Phi\partial \mathbf r/\partial \theta^{\prime\prime}$.

\section{}\label{apx:PGAderivs}
\subsection{Partial Derivatives of $f_\mathrm{R}$}
Let $f_\mathrm{R}$ be rewritten as    
\begin{equation}
    f_\mathrm{R} = \sum_{k=1}^K \log_2\left(\frac{T_k}{I_k}\right),
\end{equation}
wherein we have
\begin{subequations}
    \begin{alignat}{1}
        T_k &= \sum_{j=1}^{K}\lvert \omega_{kj}\rvert^2 + \sigma_k^2; \\
        I_k &= T_k - \lvert\omega_{kk}\rvert^2,
    \end{alignat}
\end{subequations}
such that $\omega_{kj} = \mathbf h_k \mathbf w_j$. Consequently, we can write
\begin{equation}
    \frac{\partial f_\mathrm{R}}{\partial d_n} = \frac{1}{\ln 2}\sum_k\left[\frac{1}{T_k}\frac{\partial T_k}{\partial d_n} -\frac{1}{I_k}\frac{\partial I_k}{\partial d_n}\right].
\end{equation}

Furthermore, note that $\lvert \omega_{kj}\rvert^2 = \omega_{kj}^*\omega_{kj}$ and $\partial \omega_{kj}^*/\partial d_n=\left(\partial \omega_{kj}/\partial d_n\right)^*$ since $d_n \in \mathbb{R}$, $\forall n$. Thus, it follows that
\begin{subequations}
    \begin{alignat}{1}
        \frac{\partial \lvert \omega_{kj}\rvert^2}{\partial d_n} &= \frac{\partial \omega_{kj}^*}{\partial d_n}\omega_{kj} + \omega_{kj}^* \frac{\partial \omega_{kj}}{\partial d_n}, \\
        &= 2\Re\left\{\omega_{kj}^*\frac{\partial \omega_{kj}}{\partial d_n}\right\}. \label{eq:modDer_b}
    \end{alignat}
\end{subequations}

Finally, by knowing that $\partial \omega_{kj}/\partial d_n = \partial\mathbf h_k/\partial d_n\mathbf w_j$, it is easy to show that
\begin{equation}
    \frac{\partial \mathbf h_k}{\partial d_n}=\phi_n\left[\frac{\partial U_{kn}}{\partial d_n}\boldsymbol{\upsilon}_n + U_{kn}\frac{\partial\boldsymbol{\upsilon}_n}{\partial d_n}\right],
\end{equation}
where $\boldsymbol{\upsilon}_n$ is the $n$-th row of $\mathbf \Upsilon$ and $U_{kn}$ is the $(k,n)$-th entry of the matrix $\mathbf U = \left[\mathbf u_1\text{,}\mathbf u_2\text{,}\dots\text{,}\mathbf u_K\right]^\top \in \mathbb{C}^{K\times N}$.

\subsection{Partial Derivatives of $f_\mathrm{S}$}
Consider the following:
\begin{equation}
    \frac{\partial f_\mathrm{S}}{\partial d_n} = \tr\left(\frac{\partial \mathbf J^{-1}}{\partial d_n}\right),
\end{equation}
where $\mathbf J \triangleq \mathbf F_{I} - \mathbf F_{II}\mathbf F_{{IV}}^{-1}\mathbf F_{II}^\top$ is the Schur complement of $\mathbf F_{IV}$ in the Fisher information matrix. Therefore, more conveniently we can write
\begin{equation}\label{eq:CRBder}
    \frac{\partial f_\mathrm{S}}{\partial d_n} = -\tr\left(\mathbf J^{-1}\frac{\partial \mathbf J}{\partial d_n}\mathbf J^{-1}\right),
\end{equation}
where we used $\partial(\mathbf J \mathbf J^{-1})/\partial d_n = \partial\mathbf I/\partial d_n$ for which, after applying the product rule\footnote{The derivatives are operated elementwise on the respective matrices.} for the partial derivatives of the left term and making $\partial\mathbf I/\partial d_n = 0$, one can arrive at the equivalent expression given by \eqref{eq:CRBder}.

Furthermore, as a consequence of derivations already shown in Appendix~\ref{apx:CRBderivs} and in this subsection, we have
\begin{equation}
    \dot{\mathbf J}^{(n)} = \dot{\mathbf F}_{I}^{(n)} - \frac{\dot{\mathbf F}_{II}^{(n)}\mathbf F_{II}^\top + \mathbf F_{II}(\dot{\mathbf F}_{II}^{(n)})^\top}{\nu} + \frac{\dot{\nu}^{(n)}}{\nu^2}\mathbf F_{II}\mathbf F_{II}^\top,
\end{equation}
where for notational simplicity $\partial\{\cdot\}/\partial d_n \triangleq \dot{\{\cdot\}}^{(n)}$. Likewise, by using the product rule and \eqref{eq:modDer_b} it can be shown that
\begin{equation}
    \frac{\partial \overline{\mathbf F}_{I}}{\partial d_n} = \tau\lvert\gamma\rvert^2
    \begin{bmatrix}
        a &b\\
        b&c
    \end{bmatrix},
\end{equation}
where 
\begin{subequations}
    \begin{alignat}{1}
        a &= 2\Re{\left\{\langle \mathbf A\mathbf W,\dot{\mathbf A}^{(n)}\mathbf W\rangle_F\right\}}; \\
        b &= \langle \mathbf A\mathbf W,\dot{\mathbf B}^{(n)}\mathbf W\rangle_F + \langle \dot{\mathbf A}^{(n)}\mathbf W,\mathbf B\mathbf W\rangle_F; \\
        c &= 2\Re{\left\{\langle \mathbf B\mathbf W,\dot{\mathbf B}^{(n)}\mathbf W\rangle_F\right\}}.
    \end{alignat}
\end{subequations}
The resulting matrix from the computation of $\partial \mathbf F_{II}/\partial d_n$ follows the same arrangement of \eqref{eq:Ftwo}, except for the new values for $a$ and $b$, which are now given by
\begin{subequations}
    \begin{alignat}{1}
        a &= \langle \mathbf A \mathbf W,\gamma^* \dot{\boldsymbol{\Psi}}^{(n)}\mathbf W\rangle_F + \langle \dot{\mathbf A}^{(n)} \mathbf W,\gamma^* \boldsymbol{\Psi}\mathbf W\rangle_F; \\
        b &= \langle \mathbf B \mathbf W,\gamma^* \dot{\boldsymbol{\Psi}}^{(n)}\mathbf W\rangle_F + \langle \dot{\mathbf B}^{(n)} \mathbf W,\gamma^* \boldsymbol{\Psi}\mathbf W\rangle_F.
    \end{alignat}
\end{subequations}
Also, note that  $\nu = \tau \|\boldsymbol{\Psi} \mathbf W\|_F^2$ and, consequently, $\dot{\nu}^{(n)} = 2\tau \Re\{\langle \boldsymbol{\Psi} \mathbf W,\dot{\boldsymbol{\Psi}}^{(n)}\mathbf W\rangle_F\}$. Therefore, we can write
\begin{subequations}
    \begin{alignat}{1}
        \dot{\mathbf A}^{(n)} &= \frac{\partial \boldsymbol{\chi}}{\partial d_n}\frac{\partial \mathbf v^\top}{\partial \theta^\prime} + \frac{\partial \mathbf v}{\partial \theta^\prime}\frac{\partial \boldsymbol{\chi}^\top}{\partial d_n}; \\
        \dot{\mathbf B}^{(n)} &= \frac{\partial \ddot{\boldsymbol{\chi}}}{\partial d_n}\mathbf v^\top + \mathbf v\frac{\partial \ddot{\boldsymbol{\chi}}^\top}{\partial d_n} + \frac{\partial \boldsymbol{\chi}}{\partial d_n}\ddot{\boldsymbol{\chi}}^\top \\ &\quad \ + \boldsymbol{\chi}\frac{\partial \ddot{\boldsymbol{\chi}}^\top}{\partial d_n} + \frac{\partial \ddot{\boldsymbol{\chi}}}{\partial d_n}\boldsymbol{\chi}^\top + \ddot{\boldsymbol{\chi}}\frac{\partial \boldsymbol{\chi}^\top}{\partial d_n}; \nonumber \\
        \dot{\boldsymbol{\Psi}}^{(n)} &= \frac{\partial \boldsymbol{\chi}}{\partial d_n}\boldsymbol{\psi} +\boldsymbol{\psi}^\top\frac{\partial \boldsymbol{\chi}^\top}{\partial d_n},
    \end{alignat}
\end{subequations}
where $\partial\boldsymbol{\chi}/\partial \theta^{\prime\prime} \triangleq\ddot{\boldsymbol{\chi}}$. In conclusion, the relevant partial derivatives can be finally given by
\begin{subequations}
    \begin{alignat}{1}
        \frac{\partial\boldsymbol{\upsilon}_n}{\partial d_n} &= -\jmath\varkappa\cos(\hat{\theta}) \boldsymbol{\upsilon}_n^{\mathrm{LOS}}; \\
        \frac{\partial U_{kn}}{\partial d_n} &= -\jmath\varkappa\cos(\theta_k) U_{kn}^{\mathrm{LOS}}; \\
        \frac{\partial r_n}{\partial d_n} &= -\jmath\varkappa\cos(\theta^{\prime\prime}) r_n; \\
        \frac{\partial \ddot{r}_n}{\partial d_n} &= \jmath\varkappa\sin(\theta^{\prime\prime})r_n - \varkappa\cos(\theta^{\prime\prime})D_n r_n,
    \end{alignat}
wherein $\partial r_n/\partial \theta^{\prime\prime} \triangleq\ddot{r}_n$ and $D_n = n\pi\cos(\theta^{\prime\prime}) - \varkappa\sin(\theta^{\prime\prime})d_n$.
\end{subequations}
%
}
 
\bibliographystyle{IEEEtran}
\bibliography{refs}

@book{allg:03,
  author    = {Allgower, Eugene L. and Georg, Kurt},
  title     = {Introduction to Numerical Continuation Methods},
  publisher = {Society for Industrial and Applied Mathematics},
  address   = {Philadelphia, PA},
  year      = {2003},
  series    = {Classics in Applied Mathematics},
  volume    = {45},
  doi       = {10.1137/1.9780898719154}
}

@article{barz:88,
  author  = {Barzilai, Jonathan and Borwein, Jonathan M.},
  title   = {Two-Point Step Size Gradient Methods},
  journal = {IMA Journal of Numerical Analysis},
  volume  = {8},
  number  = {1},
  pages   = {141--148},
  year    = {1988},
  doi     = {10.1093/imanum/8.1.141}
}

@INPROCEEDINGS{baj:26,
  author={Bajgai, Rishikesh and Ismail, Mohamed I. and Fouda, Mostafa},
  booktitle={2026 IEEE 5th International Conference on Computing and Machine Intelligence (ICMI)}, 
  title={{ISAC} in {6G}: Exploring Performance Metrics, Design Strategies, and Evolving Research Directions}, 
  year={2026},
  volume={},
  number={},
  pages={1-7},
  doi={10.1109/ICMI68585.2026.11539858}
}

@ARTICLE{bjorn:22,
    author={Björnson, Emil and Wymeersch, Henk and Matthiesen, Bho and Popovski, Petar and Sanguinetti, Luca and de Carvalho, Elisabeth},
    journal={IEEE Signal Process. Mag.}, 
    title={Reconfigurable Intelligent Surfaces: A signal processing perspective with wireless applications}, 
    year={2022},
    volume={39},
    number={2},
    pages={135-158},
    doi={10.1109/MSP.2021.3130549}
}

@ARTICLE{busari:26,
  author={Busari, Sherif Adeshina and Otung, Ifiok and Konur, Savas and Abd-Alhameed, Raed},
  journal={IEEE Open Journal of the Communications Society}, 
  title={A Treatise on the Taxonomy of Reconfigurable Intelligent Surfaces}, 
  year={2026},
  volume={7},
  number={},
  pages={7494-7532},
  doi={10.1109/OJCOMS.2026.3705311}
}

@article{dai:05,
  author  = {Dai, Yu-Hong and Fletcher, Roger},
  title   = {Projected {Barzilai--Borwein} Methods for Large-Scale Box-Constrained Quadratic Programming},
  journal = {Numerische Mathematik},
  volume  = {100},
  number  = {1},
  pages   = {21--47},
  year    = {2005},
  doi     = {10.1007/s00211-004-0569-y}
}

@ARTICLE{fliu:22,
  author={Liu, Fan and Cui, Yuanhao and Masouros, Christos and Xu, Jie and Han, Tony Xiao and Eldar, Yonina C. and Buzzi, Stefano},
  journal={IEEE Journal on Selected Areas in Communications}, 
  title={Integrated Sensing and Communications: Toward Dual-Functional Wireless Networks for {6G} and Beyond}, 
  year={2022},
  volume={40},
  number={6},
  pages={1728-1767},
  doi={10.1109/JSAC.2022.3156632}
}

@ARTICLE{geng:26,
  author={Geng, Yue and Cheng, Tee Hiang and Zhong, Kai and Teh, Kah Chan and Wu, Qingqing},
  journal={IEEE Transactions on Wireless Communications}, 
  title={Movable {IRS}-Aided {ISAC} Systems: Joint Beamforming and Position Optimization}, 
  year={2026},
  volume={25},
  number={},
  pages={17149-17164},
  doi={10.1109/TWC.2026.3692892}
}

@ARTICLE{hu:26,
  author={Hu, Hanwen and An, Jiancheng and Gan, Lu and Li, Hongbin and Al-Dhahir, Naofal and Karagiannidis, George K. and Nallanathan, Arumugam},
  journal={IEEE Transactions on Wireless Communications}, 
  title={Weighted Sum-Rate Enhancement for Flexible Intelligent Metasurface-Assisted Multicell Systems}, 
  year={2026},
  volume={25},
  number={},
  pages={18579-18595},
  doi={10.1109/TWC.2026.3701359}
}

@INPROCEEDINGS{huang:26,
  author={Huang, Hailun and Cao, Yuwen and He, Jiguang and Ohtsuki, Tomoaki},
  booktitle={2026 IEEE 104th Vehicular Technology Conference (VTC2026-Fall)}, 
  title={Flexible Intelligent Metasurface-Aided {ISAC}: User Fairness Optimization and Performance Evaluation}, 
  year={2026},
  volume={},
  number={},
  pages={1-6},
  doi={10.1109/VTC2026-Fall68024.2026.11758353}
}

@book{kay:93,
  author    = {Steven M. Kay},
  title     = {Fundamentals of Statistical Signal Processing: Estimation Theory},
  volume    = {1},
  publisher = {Prentice Hall},
  address   = {Upper Saddle River, NJ, USA},
  year      = {1993},
  isbn      = {978-0-13-345711-7}
}

@ARTICLE{li:25,
  author={Li, Hongyu and Nerini, Matteo and Shen, Shanpu and Clerckx, Bruno},
  journal={IEEE Communications Surveys \& Tutorials}, 
  title={A Tutorial on Beyond-Diagonal Reconfigurable Intelligent Surfaces: Modeling, Architectures, System Design and Optimization, and Applications}, 
  year={2026},
  volume={28},
  number={},
  pages={4086-4126},
  doi={10.1109/COMST.2025.3647003}
}

@book{noc:06,
    author    = {Nocedal, Jorge and Wright, Stephen J.},
    title     = {Numerical Optimization},
    edition   = {2},
    publisher = {Springer},
    address   = {New York},
    year      = {2006},
    series    = {Springer Series in Operations Research and Financial Engineering},
    doi       = {10.1007/978-0-387-40065-5},
    isbn      = {978-0-387-30303-1}
}

@ARTICLE{pedro:25,
  author={Souza, Pedro H. C. de and Pereira, Luiz A. M. and Gómez, Faustino Reyes and Materón, Elsa Maria and Mejía-Salazar, Jorge Ricardo and Mendes, Luciano Leonel},
  journal={IEEE Access}, 
  title={Lightweight Gradient Descent Optimization for Mitigating Hardware Imperfections in {RIS} Systems}, 
  year={2025},
  volume={13},
  number={},
  pages={206322-206330},
  doi={10.1109/ACCESS.2025.3639813}
}

@ARTICLE{peng:26,
  author={Peng, Xingyu and Tao, Qin and Liang Guan, Yong and Chen, Xiaoming},
  journal={IEEE Transactions on Wireless Communications}, 
  title={Exploiting Movable Elements of Intelligent Reflecting Surface for Enhancement of Integrated Sensing and Communication}, 
  year={2026},
  volume={25},
  number={},
  pages={1717-1733},
  doi={10.1109/TWC.2025.3592747}
}

@ARTICLE{piv:26,
  author={Pivoto, Diego Gabriel Soares and Figueiredo, Felipe A. P. de and Cavdar, Cicek and Tejerina, Gustavo Rodrigues de Lima and Mendes, Luciano Leonel},
  journal={IEEE Communications Surveys \& Tutorials}, 
  title={A Comprehensive Survey of Machine Learning Applied to Resource Allocation in Wireless Communications}, 
  year={2026},
  volume={28},
  number={},
  pages={1986-2053},
  doi={10.1109/COMST.2025.3552370}
}

@ARTICLE{rliu:24,
  author={Liu, Rang and Li, Ming and Liu, Qian and Lee Swindlehurst, A.},
  journal={IEEE Transactions on Wireless Communications}, 
  title={{SNR/CRB}-Constrained Joint Beamforming and Reflection Designs for {RIS-ISAC} Systems}, 
  year={2024},
  volume={23},
  number={7},
  pages={7456-7470},
  doi={10.1109/TWC.2023.3341429}
}

@ARTICLE{rodr:23,
  author={Rodrigues Dias Filgueiras, Hugo and Saia Lima, Eduardo and Sêda Borsato Cunha, Matheus and De Souza Lopes, Celso Henrique and De Souza, Letícia Carneiro and Borges, Ramon Maia and Augusto Melo Pereira, Luiz and Henrique Brandão, Tiago and Andrade, Tomás Powell Villena and Alexandre, Luciano Camilo and Neto, Geraldo and Linhares, Agostinho and Mendes, Luciano Leonel and Romero, Murilo Araujo and Cerqueira S., Arismar},
  journal={IEEE Access}, 
  title={Wireless and Optical Convergent Access Technologies Toward {6G}}, 
  year={2023},
  volume={11},
  number={},
  pages={9232-9259},
  doi={10.1109/ACCESS.2023.3239807}
}

@ARTICLE{shen:10,
  author={Shen, Yuan and Win, Moe Z.},
  journal={IEEE Transactions on Information Theory}, 
  title={Fundamental Limits of Wideband Localization— Part {I}: A General Framework}, 
  year={2010},
  volume={56},
  number={10},
  pages={4956-4980},
  doi={10.1109/TIT.2010.2060110}
}

@article{singh:25,
  author  = {Singh, Shatakshi and Samal, Umashankar},
  title   = {Integrated Sensing and Communication in Next-Generation Wireless Networks: Insights and Trends},
  journal = {International Journal of Communication Systems},
  volume  = {38},
  number  = {5},
  pages   = {e70014},
  month   = mar,
  year    = {2025},
  doi     = {10.1002/dac.70014}
}

@article{towns:16,
  author  = {James Townsend and Niklas Koep and Sebastian Weichwald},
  title   = {Pymanopt: A {Python} Toolbox for Optimization on Manifolds using Automatic Differentiation},
  journal = {Journal of Machine Learning Research},
  volume  = {17},
  number  = {137},
  pages   = {1--5},
  year    = {2016}
}

@ARTICLE{ye:26,
  author={Ye, Junjie and Zhang, Peichang and Li, Xiao-Peng and Huang, Lei and Liu, Yuanwei},
  journal={IEEE Transactions on Communications}, 
  title={Joint Beamforming and Position Optimization for Fluid {RIS}-Aided {ISAC} Systems}, 
  year={2026},
  volume={74},
  number={},
  pages={11422-11438},
  doi={10.1109/TCOMM.2026.3712558}
}

@ARTICLE{yin:25,
  author={Yin, Haoran and Tang, Yanqun and Bemani, Ali and Kountouris, Marios and Zhou, Yu and Zhang, Xingyao and Liu, Yuqing and Chen, Gaojie and Yang, Kai and Liu, Fan and Masouros, Christos and Li, Shuangyang and Caire, Giuseppe and Xiao, Pei},
  journal={IEEE Wireless Communications}, 
  title={Affine Frequency Division Multiplexing: Extending {OFDM} for Scenario-Flexibility and Resilience}, 
  year={2025},
  volume={32},
  number={6},
  pages={200-208},
  doi={10.1109/MWC.2025.3600081}
}

@ARTICLE{zhang:23,
  author={Zhang, Zijian and Dai, Linglong},
  journal={Tsinghua Science and Technology}, 
  title={Reconfigurable Intelligent Surfaces for {6G}: Nine Fundamental Issues and One Critical Problem}, 
  year={2023},
  volume={28},
  number={5},
  pages={929-939},
  doi={10.26599/TST.2023.9010001}
}

@ARTICLE{zhang:26,
  author={Zhang, Qian and Zhao, Yufei and An, Jiancheng and Dong, Zheng and Guan, Yong Liang and Liu, Ju and Yuen, Chau},
  journal={IEEE Transactions on Vehicular Technology}, 
  title={Cramér–{R}ao Bound Minimization for Flexible Intelligent Metasurface-Enabled {ISAC} Systems}, 
  year={2026},
  volume={75},
  number={10},
  pages={25331-25336},
  doi={10.1109/TVT.2026.3701078}
}

@ARTICLE{zhangJ:26,
  author={Zhang, Jiaqi and Li, Qingchao and Fang, Kun and Wang, Zhipeng and Zhang, Deyou and Li, Hongyu and Clerckx, Bruno},
  journal={IEEE Communications Magazine}, 
  title={Spherical Stacked Intelligent Metasurfaces: {A} Paradigm for Full-Space Wave-Domain Processing}, 
  year={2026},
  volume={},
  number={},
  pages={1-8},
  doi={10.1109/MCOM.001.2600020}
}

\vfill

\end{document}